# Deep learning approach to the ground- and excited-state energies of particles in arbitrary one-dimensional confinement

Adrian Radu

Department of Physics, National University of Science and Technology POLITEHNICA Bucharest, 313 Splaiul Independenței, Bucharest, RO-060042, Romania

radu.adrian@upb.ro

## Abstract

Feed-forward neural networks with two hidden layers are used to predict the energies of the three lowest bound states of a particle in arbitrary one-dimensional confinement, with a separate network for each level. The networks take the discretized potential (1,501 points) directly as input and are trained on finite-difference solutions for 87,500 potentials that combine smooth Fourier-type profiles and piecewise-constant multi-step profiles. On the training set the root mean square errors are $(1.3–2.0) \times 10^{-4}$ in units of the barrier height, i.e. $(2.4–3.3) \times 10^{-3}$ of the spread of the energies, and on an independent validation set they are only 12–14% larger. Generalization is tested on two sets of potentials produced by different algorithms, shape-preserving piecewise cubic Hermite (PCHIP) and nearest-node interpolation of random nodes. There the errors grow 3–5 times. The second level has the largest errors on all data sets, while the third, learned most accurately relative to its spread, is the most sensitive to the change of generator: its normalized root mean square error (NRMSE) grows by a factor of 4.4–5.8, against 2.3–3.1 for the ground state, and it is also systematically overestimated. On 14 analytically defined wells the errors remain within the spread of the test errors, except where the energies lie below the range covered by the training data.

## 1. Introduction

Machine learning has become a standard tool across the physical sciences, from particle physics and cosmology to quantum many-body systems and materials modelling [1]. In quantum mechanics, neural networks have been applied to the Schrödinger equation (SE) along two broad lines, which differ in what the network is asked to learn. A survey of these developments, mainly in quantum chemistry, is given by Manzhos [2].

In the first line, the network is a trial representation of the wave function for one given Hamiltonian, and its parameters are optimized so that the SE is satisfied. The idea goes back to Lagaris *et al.* [3], who used feed-forward networks to solve quantum eigenvalue problems, and to Sugawara [4], who optimized a perceptron-type wave function with a micro-genetic algorithm for one-dimensional (1D) model potentials. The approach was later extended to interacting systems. Neural-network quantum states were introduced for many-body spin models [5], and deep variational ansätze such as the networks of Han *et al.* [6], FermiNet [7], and PauliNet [8] reached near-exact accuracy for small molecules. Physics-informed neural networks (PINNs) [9] belong to the same family: the residual of the differential equation enters the loss function, and the method has been adapted to quantum eigenvalue problems such as single and multiple finite wells [10]. Normalization can also be built into the network itself [11], and the implementation of such losses for quantum spectra is described in a recent tutorial [12]. Excited states remain considerably harder than the ground state in this setting. Specific states can be targeted within a given symmetry sector [13]. Li *et al*. [14] obtained several of the lowest states of a static SE at once, by keeping the network wave functions mutually orthogonal. Other approaches minimize the energy variance [15], add overlap penalties in variational Monte Carlo [16], or, in 1D, use a single network that takes the energy as an input [17]. Only recently has a general variational scheme been proposed that obtains excited states without state-specific tuning [18]. Most of these methods, however, solve one problem at a time: a new potential requires a new optimization. Networks that take the system parameters as inputs [19], or that share weights across nuclear geometries [20, 21], across molecules [22], and for excited-state surfaces [23], partly lift this limitation, but only within a parametric family of Hamiltonians.

In the second line, which is the one followed here, the network learns the map from the confining potential to the physical quantities of interest from a large set of precomputed solutions and is then applied to potentials it has never seen. When many related wells need to be evaluated, supervised learning shifts much of the computational cost to the generation of the training set, and testing on a separate family of potentials shows how much of that investment carries over to new problems. Early examples come from density-functional theory, where kernel methods learned the kinetic energy of non-interacting fermions in 1D boxes [24] and later bypassed the Kohn–Sham equations altogether [25].

In a 2022 work [26] we investigated supervised learning of ground-state energies and wave functions in 1D wells with a variety of potential profiles. We compared two network designs on two sets of potentials and discussed representing the wave function by sampled values. The study was a direct precursor to a two-dimensional (2D) paper published in 2023 [27], and it helped separate the underlying idea of learning the map from potential to state from the effects of increasing dimensionality. In [27] we studied the time-independent SE for a particle with constant effective mass in a 2D well with finite walls. In dimensionless form, the potential could have an irregular profile and boundary within the confinement region and was constant outside it. The network learned to map the potential sampled on a mesh to the ground-state energy and wave function, with finite element method calculations providing the training examples. The architecture had two hidden layers and 2,764 subnetworks for the wave-function values, plus one for the energy. The training and validation sets each contained 100,000 potentials, and an equally large third set was generated by a different algorithm. Wave-function overlap, mean position, and energy errors provided complementary measures of accuracy. We also tested analytically prescribed symmetric wells and examined the ground-state energy of a double well. Excited-state prediction was identified there as one of the directions for further work, and it is the subject of the present paper.

Several other papers are relevant here for how they learn the map from potentials to spectra, for their methodological contributions, and for the representative systems on which they are demonstrated. Mills *et al.* [28] take an electrostatic potential on a 2D grid and estimate the ground-state energy of an electron using a convolutional neural network. The authors use four classes of potential and report a median absolute error of 1.49 mHa for the ground-state energy on randomly generated potentials. They separately examine the kinetic energy and the energy of the first excited state. This paper is a direct precedent for our work, including the prediction of an excited-state energy as a scalar output. Lantz *et al.* [29] use neural networks both to predict a spectrum from a potential and to construct a potential compatible with a prescribed spectrum. The inverse task is relevant to designing wells with target energy levels. Its interpretation, however, depends on the families of potentials represented in training, since a finite set of energies generally admits several compatible profiles. Pilati and Pieri [30] studied the three lowest levels of a particle in 1D optical speckle disorder. They found that the excited-state energies can also be learned, with somewhat lower accuracy and with deeper networks. The same group extended the analysis to systems of a few interacting bosons [31]. Grubišić *et al*. [32] used deep networks to approximate the map from random confining potentials to the localized ground state and to the associated landscape function. Domingo and Borondo [33] trained networks on Hamiltonians with known analytical solutions and used them to generate ground- and excited-state vibrational wave functions for more complex molecular potentials. Ogure [34] trained networks on 1D potentials and their eigenvalues in order to examine what physical information the trained network actually captures.

For a single 1D potential, a direct numerical solution by finite differences or finite elements is fast. The value of a trained network therefore lies in tasks that require the spectrum of very large numbers of potentials, such as the design and optimization of semiconductor heterostructures. Correa Hernandez and Gmachl [35] used a multilayer perceptron to screen several hundred million quantum cascade laser designs, a task impractical with a conventional Schrödinger solver. Hu *et al.* [36] used a pre-trained forward network as the evaluator inside an inverse-design loop for quantum cascade laser active regions. In such applications the network must be reliable for confinement shapes that differ from those of the training data, and for excited levels, since intersubband transitions involve more than one state.

Two aspects remain insufficiently explored in the supervised studies cited above. First, the test sets are usually new realizations drawn from the same statistical ensemble as the training set [30, 31], so the reported accuracy measures interpolation rather than generalization to genuinely different confinement profiles. Second, the confining potentials considered are typically smooth or statistically homogeneous, whereas realistic quantum wells contain abrupt band offsets, steps, and asymmetric profiles. In the present work we address both aspects. Using modified versions of the generation algorithms introduced in [26], we train networks on smooth Fourier-type profiles and on piecewise-constant, multi-step profiles. We then test them on profiles obtained by shape-preserving piecewise cubic interpolation or nearest-node interpolation of random nodes, a family never seen during training. Only potentials with at least three bound states are kept, and each of the four sets is reduced to the same size of 87,500 samples. The full discretized potential (1,501 points) is used as input, without any feature extraction, so that sharp variations are preserved. A separate network with the same architecture and the same training conditions is used for each of the three lowest bound levels. This allows a direct comparison of how the prediction accuracy changes from the ground state to the second excited state. In addition, the networks are tested on analytically prescribed wells, including asymmetric ones, for which no symmetry of the potential can be exploited.

The structure of the paper is as follows. Section 2 contains the statement of the problem and the mathematical principles of our approach. Section 3 presents the training of the neural networks, the validation of the results, and their testing based on the accuracy indicators.

General conclusions are given in Section 4. Details of the generation of the potentials and of the selection of the samples are given in the Appendix.

## 2. Methods

### 2.1. One-dimensional Schrödinger equation and sample data

We consider a particle with constant effective mass $m^*$ confined along the $x$ axis by an arbitrary potential $V(x)$. Its stationary states are given by the time-independent Schrödinger equation in one spatial dimension:

$$-\frac{\hbar^2}{2m^*}\frac{d^2\varphi}{dx^2} + V(x)\,\varphi = E\,\varphi. \tag{1}$$

Lengths are scaled by the half-width $L$ of the potential well and energies by the barrier height $V_o$, so that $\xi = x/L$, $v = V/V_o$, and $e = E/V_o$. Equation (1) then takes the dimensionless form

$$-\frac{1}{\mu}\frac{d^2\psi}{d\xi^2} + v(\xi)\,\psi = e\,\psi, \tag{2}$$

where $\mu = \frac{2m^*V_oL^2}{\hbar^2}$; we set $\mu = 20$ in all calculations presented in this work. The equation is solved on the computational domain $\xi \in [-3,3]$, with Dirichlet conditions $\psi(\pm 3) = 0$ at its boundaries. The well occupies the region $|\xi| \leq 1$; outside it, in the barrier regions $1 < |\xi| \leq 3$, the potential is $v = 1$. Inside the well, the potential is an arbitrary function with $0 \leq v(\xi) \leq 0.3 + 0.7\,\xi^2$, so a state is bound when its energy is below 1. The upper bound on the potentials is chosen so that most of them support three bound states. The interval is discretized by a set $\Xi_M$ of $M = 1{,}501$ equidistant nodes (step 0.004), 501 of which lie in the well. A sample $\sigma$ consists of the potential values at these nodes, $v_\sigma(\Xi_M)$, and the first three eigenvalues $e_\sigma^n$, $n = 1,2,3$, obtained with the three-point finite-difference approximation of Eq. (2). The accuracy of these reference energies was checked on 2,000 random training samples by repeating the calculation with half the step: the root mean square differences are $2.8 \times 10^{-6}$, $5.8 \times 10^{-6}$, and $7.6 \times 10^{-6}$ for the three levels, and the largest difference is $1.5 \times 10^{-5}$. These values are one to two orders of magnitude below the errors of the networks reported in Section 3, so the reference energies do not limit the attainable accuracy. This check concerns only the discretization. The problem itself is defined on the computational domain $[-3, 3]$, whose boundaries $\xi = \pm 3$ lie at the outer ends of the barrier regions $1 < |\xi| \leq 3$ and carry the Dirichlet conditions. Moving these domain boundaries changes the energies of the first two levels by less than $3 \times 10^{-5}$, but those of weakly bound third states by up to $6 \times 10^{-3}$ (Appendix A.4).

The potentials inside the well are produced by four random generators: smooth profiles given by a random Fourier series with 10 harmonics (type A); step profiles given by a random series of 5 square waves (type B); smooth profiles interpolated through 4 to 14 random nodes with shape-preserving piecewise cubic Hermite interpolation (PCHIP, type C); and step profiles in which each point takes the value of the nearest random node (type D); their construction is detailed in the Appendix. The training set combines 50,000 potentials of type A and 50,000 of type B, and the validation set combines 50,000 other potentials of each of these two types. Two test sets, of 100,000 potentials of type C and 100,000 of type D, contain potential shapes never used in training, so they measure genuine generalization rather than interpolation within the training ensemble. Only samples in which all three states are bound, i.e. $e_\sigma^3 < 1$, are retained (between 87,859 and 97,018 samples per set), and the first $S = 87{,}500$ bound samples of each set are used.

## 2.2. Neural network architecture and underlying functions

A separate network is built for each energy level $n$. All networks have the same architecture: an input layer of $M$ nodes receiving the potential $v_\sigma(\Xi_M)$, two hidden layers of $P_1 = 75$ and $P_2 = 51$ neurons, and a single output node giving the estimated energy $\tilde{e}_\sigma^{\,n}$. Each network is trained independently of the others. With two hidden layers, i.e. two successive nonlinear transformations of the input, the networks have the minimal depth of a deep architecture.

The first hidden layer reads

$$(h_1)_\sigma^n = H_1 \tanh[\Lambda_1^n \cdot v_\sigma(\Xi_M) + b_1^n], \tag{3}$$

where $\Lambda_1^n$ is a $P_1 \times M$ weight matrix, $b_1^n$ is a bias vector of length $P_1$, and $H_1 = 3$ is a scale coefficient. The second hidden layer is

$$(h_2)_\sigma^n = H_2 \tanh[\Lambda_2^n \cdot (h_1)_\sigma^n + b_2^n], \tag{4}$$

with the $P_2 \times P_1$ weight matrix $\Lambda_2^n$, the bias vector $b_2^n$, and the scale coefficient $H_2 = 2$. The output node is linear:

$$\tilde{e}_\sigma^{\,n} = \Lambda_0^n \cdot (h_2)_\sigma^n + b_0^n, \tag{5}$$

where $\Lambda_0^n$ is a row vector of length $P_2$ and $b_0^n$ is a scalar. Combining Eqs. (3)–(5), the network computes

$$\tilde{e}_\sigma^{\,n} = H_2 \Lambda_0^n \cdot \tanh[H_1 \Lambda_2^n \cdot \tanh[\Lambda_1^n \cdot v_\sigma(\Xi_M) + b_1^n] + b_2^n] + b_0^n. \tag{6}$$

The hyperbolic tangent is kept in the hidden layers because it is smooth and its derivative is expressed through the function itself, $d[H\tanh(z)]/dz = H[1 - \tanh^2(z)]$. The bias terms remove two limitations of a bias-free network: without them, each hidden layer would be an odd function of its input, and the output would vanish for the zero potential. The output is linear rather than sigmoidal. Although all energies lie in (0, 1), the third level frequently approaches the upper limit. A sigmoid output saturates there, its derivative tends to zero, and these samples are learned slowly. The linear output has a unit derivative over the whole range, so all samples contribute equally to the weight updates.

### 2.3. Loss function, weight optimization and network training

At each iteration $\tau$, a batch (mini-batch) $\mathcal{B}_\tau$ of $S' = 5{,}100$ distinct samples is drawn at random from the training set. The loss of network $n$ is the mean squared error over the batch:

$$L^n(\tau) = \frac{1}{S'} \sum_{\sigma \in \mathcal{B}_\tau} [\tilde{e}_\sigma^{\,n}(\tau) - e_\sigma^n]^2. \tag{7}$$

Averaging, rather than summing, makes the gradient magnitude independent of the batch size, so $S'$ can be changed without retuning the learning rate.

All samples in the batch are processed simultaneously. Their potentials are gathered as columns of the $M \times S'$ matrix $\mathbf{V}$, and the hidden-layer outputs become the matrices

$$\mathbf{A}_1 = H_1 \tanh[\Lambda_1^n \mathbf{V} + b_1^n \mathbf{1}^T], \tag{8}$$

$$\mathbf{A}_2 = H_2 \tanh[\Lambda_2^n \mathbf{A}_1 + b_2^n \mathbf{1}^T], \tag{9}$$

$$\tilde{\mathbf{e}}^{\,n} = \Lambda_0^n \mathbf{A}_2 + b_0^n \mathbf{1}^T, \tag{10}$$

where $\mathbf{1}$ is a column vector of $S'$ ones and $\tilde{\mathbf{e}}^{\,n}$ is the row vector of estimated energies. The gradient of the loss is obtained by back-propagation. With the row vector of scaled residuals $\mathbf{g} = 2(\tilde{\mathbf{e}}^{\,n} - \mathbf{e}^n)/S'$, the derivatives with respect to the output parameters are

$$\frac{\partial L^n}{\partial \Lambda_0^n} = \mathbf{g}\, \mathbf{A}_2^T, \tag{11}$$

$$\frac{\partial L^n}{\partial b_0^n} = \mathbf{g}\, \mathbf{1}. \tag{12}$$

The error is propagated to the second hidden layer through

$$\mathbf{D}_2 = [(\Lambda_0^n)^T \mathbf{g}] \odot H_2 [1 - (\mathbf{A}_2/H_2)^{\circ 2}], \tag{13}$$

$$\frac{\partial L^n}{\partial \Lambda_2^n} = \mathbf{D}_2 \mathbf{A}_1^T, \tag{14}$$

$$\frac{\partial L^n}{\partial b_2^n} = \mathbf{D}_2 \mathbf{1}, \tag{15}$$

and to the first hidden layer through

$$\mathbf{D}_1 = [(\Lambda_2^n)^T \mathbf{D}_2] \odot H_1 [1 - (\mathbf{A}_1/H_1)^{\circ 2}], \tag{16}$$

$$\frac{\partial L^n}{\partial \Lambda_1^n} = \mathbf{D}_1 \mathbf{V}^T, \tag{17}$$

$$\frac{\partial L^n}{\partial b_1^n} = \mathbf{D}_1 \mathbf{1}, \tag{18}$$

where $\odot$ denotes the element-wise product and $(\cdot)^{\circ 2}$ the element-wise square. In this form, one iteration requires only a few matrix products, the most expensive being $\Lambda_1^n \mathbf{V}$ and $\mathbf{D}_1 \mathbf{V}^T$, each of order $P_1 M S'$ operations.

The weights and biases are updated with the Adam algorithm [37]. For any parameter $\theta \in \{\Lambda_1^n, b_1^n, \Lambda_2^n, b_2^n, \Lambda_0^n, b_0^n\}$ with gradient $G(\tau) = \partial L^n / \partial \theta$, two moving averages are maintained, of the gradient and of its element-wise square:

$$m(\tau) = \beta_1 \, m(\tau - 1) + (1 - \beta_1) \, G(\tau), \tag{19}$$

$$s(\tau) = \beta_2 \, s(\tau - 1) + (1 - \beta_2) \, G(\tau)^{\circ 2}, \tag{20}$$

starting from $m(0) = s(0) = 0$. After the initial bias of these averages is corrected, each parameter is updated element-wise as

$$\theta(\tau + 1) = \theta(\tau) - \lambda \, \frac{m(\tau)/(1 - \beta_1^\tau)}{\sqrt{s(\tau)/(1 - \beta_2^\tau)} + \epsilon}, \tag{21}$$

with $\beta_1 = 0.9$, $\beta_2 = 0.999$, and $\epsilon = 10^{-8}$. The ratio in Eq. (21) is dimensionless and typically of order unity or smaller, so the learning rate $\lambda$ sets the characteristic magnitude of the step of each parameter, $|\Delta\theta| \lesssim \lambda$ [37], regardless of the gradient magnitude. Each parameter thus receives its own effective step size, which speeds up convergence considerably compared with plain gradient descent.

The weights are initialized from normal distributions with zero mean and standard deviations $1/\sqrt{M}$, $1/\sqrt{P_1}$, and $1/\sqrt{P_2}$ for $\Lambda_1^n$, $\Lambda_2^n$, and $\Lambda_0^n$, respectively, i.e. the inverse square root of the number of inputs of each layer. This keeps the arguments of the hyperbolic tangents of order unity from the first iteration. The hidden biases start from zero, and $b_0^n$ starts from the mean energy of level $n$ over the training set.

Each network is trained for $10^6$ iterations with the learning rate $\lambda_0 = 10^{-5}$, followed by $10^5$ iterations with $\lambda_0/10$ and $10^4$ iterations with $\lambda_0/100$; the moving averages of Adam are restarted at the first reduction. With a constant learning rate, the parameters keep oscillating around the minimum with steps of order $\lambda$, and the state reached at the last iteration carries a random offset of the estimated energies, common to all samples. The two final stages damp this oscillation and remove the offset, while reducing the training loss by about 30%. All computations are performed in single precision; the trained parameters are stored in double precision.

### 2.4. Testing of the networks and accuracy indicators

The trained networks are applied to the training set, to the validation set, and to the two test sets. For each sample $\sigma$ and level $n$, the error of the estimated energy is

$$\Delta e_\sigma^n = \tilde{e}_\sigma^n - e_\sigma^n. \tag{22}$$

The error is kept with its sign, so that its distribution reveals both the spread of the estimates and any systematic offset. It is represented as a probability density, with bins of fixed width $2 \times 10^{-5}$, common to all levels and data sets. Since the energies are scaled by the barrier height, $\Delta e_\sigma^n$ is directly comparable between levels. A relative error, $\Delta e_\sigma^n / e_\sigma^n$, would not be: the ground-state energies are the smallest, and the same absolute error would appear several times larger for $n = 1$.

To summarize the accuracy of each level in a single number, the root mean square error is normalized by the spread of the exact energies of that level over the data set, which gives the normalized root mean square error (NRMSE):

$$\mathrm{NRMSE}^n = \frac{1}{\mathrm{std}(e^n)} \left[ \frac{1}{S} \sum_\sigma (\Delta e_\sigma^n)^2 \right]^{1/2}. \tag{23}$$

A value of 1 corresponds to a network that always returns the mean energy of the level, and the ideal value is zero. The indicator is related to the coefficient of determination by ${R_n}^2 = 1 - \left(\mathrm{NRMSE}^n\right)^2$. Comparing the values on the training and validation sets shows whether the network merely reproduces the training samples, while the test sets show how well it generalizes to potential shapes it has never seen.

## 3. Calculations and results

### 3.1. Statistical properties of the data sets

Before training, it is useful to see how the reference energies are distributed in each data set: in [26], the learning speed of the networks for the wave-function values was found to depend directly on the spread of these values over the training set. Table 1 gives the mean value and the standard deviation of the three energies in the four data sets, and Fig. 1 shows their probability densities.

**Table 1.** Mean value and standard deviation (std) of the energies of the three levels in the four data sets (87,500 bound samples each).

| Data set | mean $e^1$ | std $e^1$ | mean $e^2$ | std $e^2$ | mean $e^3$ | std $e^3$ |
| --- | --- | --- | --- | --- | --- | --- |
| Training (A + B) | 0.2551 | 0.0438 | 0.5700 | 0.0609 | 0.9057 | 0.0602 |
| Validation (A + B) | 0.2551 | 0.0437 | 0.5706 | 0.0607 | 0.9060 | 0.0599 |
| Test C | 0.2673 | 0.0571 | 0.5704 | 0.0698 | 0.9086 | 0.0525 |
| Test D | 0.2676 | 0.0557 | 0.5699 | 0.0674 | 0.9077 | 0.0518 |

The training and validation sets, built from the same two generators, have practically identical energy distributions. The test sets differ: the ground-state energies are shifted upwards and spread more widely, the second level spreads more widely, and the third level is more concentrated. Compared with the central 99% of the training energies (between the 0.5% and 99.5% quantiles), 6.3% (test C) and 5.6% (test D) of the ground-state energies fall outside, against 2.8% and 2.4% for the second level and 1.4% and 1.3% for the third. The test sets therefore require some extrapolation in energy, most of all for the ground state.

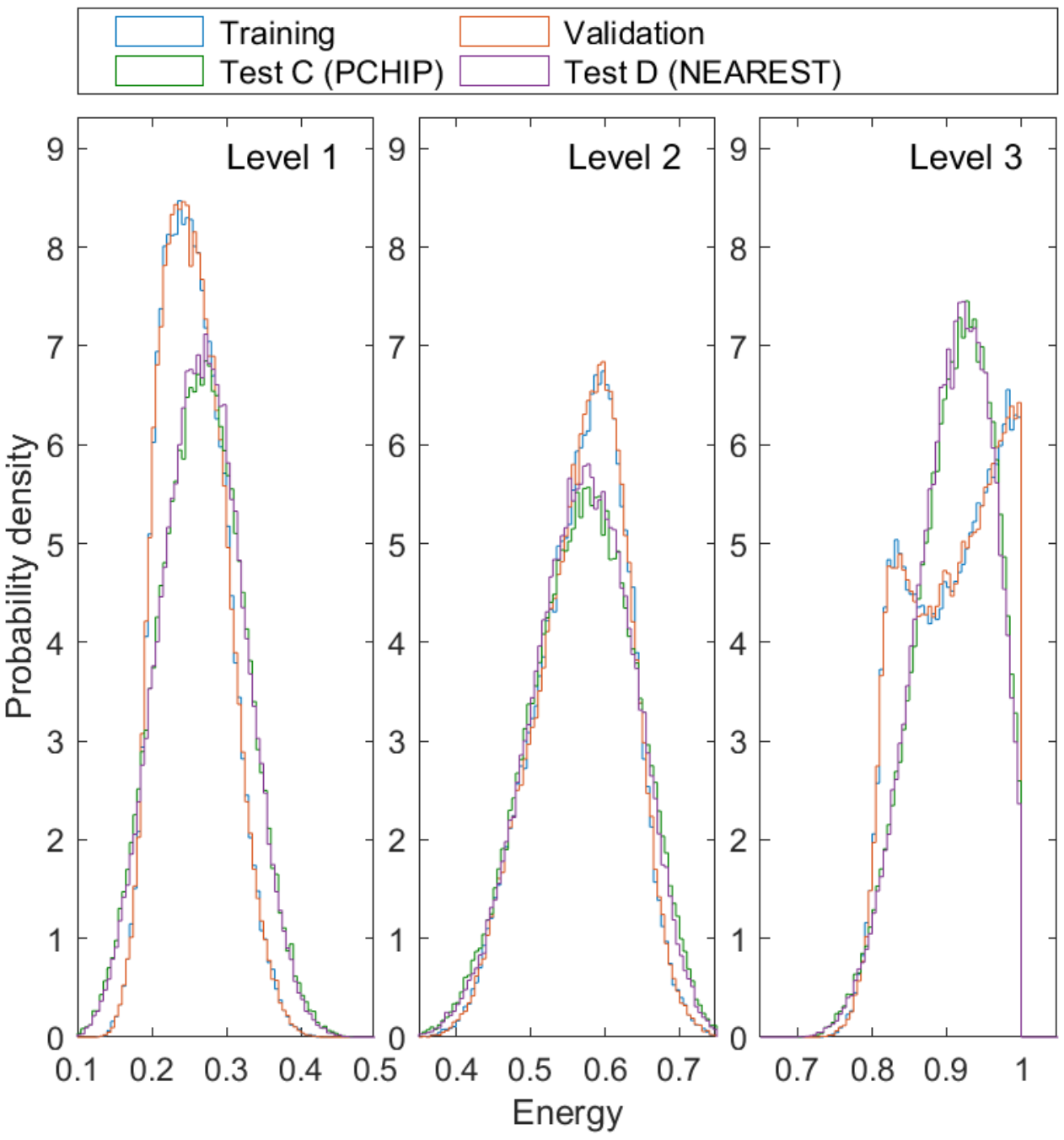

**Fig. 1.** Probability densities, normalized to unit area, of the exact energies of the three levels in the training, validation, and test data sets. Bins of width 0.005; the energy window has the same length, 0.4, in all panels.

Figure 1 also shows a qualitative difference for the third level. In the training and validation sets, its distribution has two maxima, near 0.83 and just below the bound-state limit $e^3 = 1$, whereas in the test sets it has a single maximum near 0.92. Both maxima are present separately for the potentials of type A and of type B, so they do not result from mixing the two types. The maximum near 1 is produced by the selection of the samples with three bound states: this selection keeps 87.9% of the training potentials, but about 97% of the test potentials, so it cuts the distribution of $e^3$ of types A and B close to its maximum, while it leaves that of types C and D almost intact. The networks for the third level are thus trained on many weakly bound states, which are much rarer in the test sets; this difference may contribute to the systematic overestimation of $e^3$ on the test sets discussed in Section 3.3.

### 3.2. Learning curves

Figure 2 shows the training loss, as the root mean square error on the batch, during the $1.11 \times 10^6$ iterations of each network, on logarithmic scales. The three curves have the same shape. The loss falls by about two orders of magnitude within the first $10^4$ iterations, to $6.0 \times 10^{-3}$, $4.9 \times 10^{-3}$, and $3.2 \times 10^{-3}$ for levels 1, 2, and 3. It then decreases much more slowly, reaching $4.3 \times 10^{-4}$, $6.8 \times 10^{-4}$, and $4.6 \times 10^{-4}$ after $10^5$ iterations and $1.6 \times 10^{-4}$, $2.4 \times 10^{-4}$, and $1.8 \times 10^{-4}$ after $10^6$ iterations (medians over the preceding 1,000 iterations).

During the first few tens of iterations, the loss of levels 1 and 3 shows damped oscillations (marked by the arrow in Fig. 2), with a constant period of about 8 iterations for level 3 and about 20 iterations for level 1. They are a consequence of the Adam momentum ($\beta_1 = 0.9$). Adam updates all parameters with steps of comparable size, of order $\lambda_0$, so the accumulated momentum carries the parameters past the minimum and back several times before it decays. Whether these oscillations appear depends on the random initialization of the weights; for level 2 the initial decrease is smooth.

At the constant learning rate $\lambda_0$, the loss does not settle at a constant value but keeps fluctuating strongly around its slowly decreasing mean. Between iterations $9.5 \times 10^5$ and $10^6$, the mean loss is $1.9 \times 10^{-4}$, $2.8 \times 10^{-4}$, and $2.0 \times 10^{-4}$ for levels 1, 2, and 3, above the medians given above because of the spikes, which reach up to $(7.6–9.4) \times 10^{-4}$. These fluctuations are not the noise of the random batches, which is much smaller, but the oscillation of the parameters around the minimum with steps of order $\lambda_0$. At the last iteration of this stage, the networks for levels 1 and 2 carried a mean offset of the estimated energies of $-1.7 \times 10^{-4}$ and $+1.5 \times 10^{-4}$, respectively, comparable to their error spread. The inset of Fig. 2 shows that the reduction of the learning rate to $\lambda_0/10$ damps the oscillation almost immediately: the mean loss drops by 26–30%, to $1.30 \times 10^{-4}$, $2.05 \times 10^{-4}$, and $1.48 \times 10^{-4}$, the loss becomes practically constant, with a standard deviation of $(3–4) \times 10^{-6}$, and the offset vanishes (below $10^{-5}$). The last stage, with $\lambda_0/100$, lowers the mean loss by only about 3%, to the final values $1.26 \times 10^{-4}$, $1.99 \times 10^{-4}$, and $1.44 \times 10^{-4}$, indicating that training has converged.

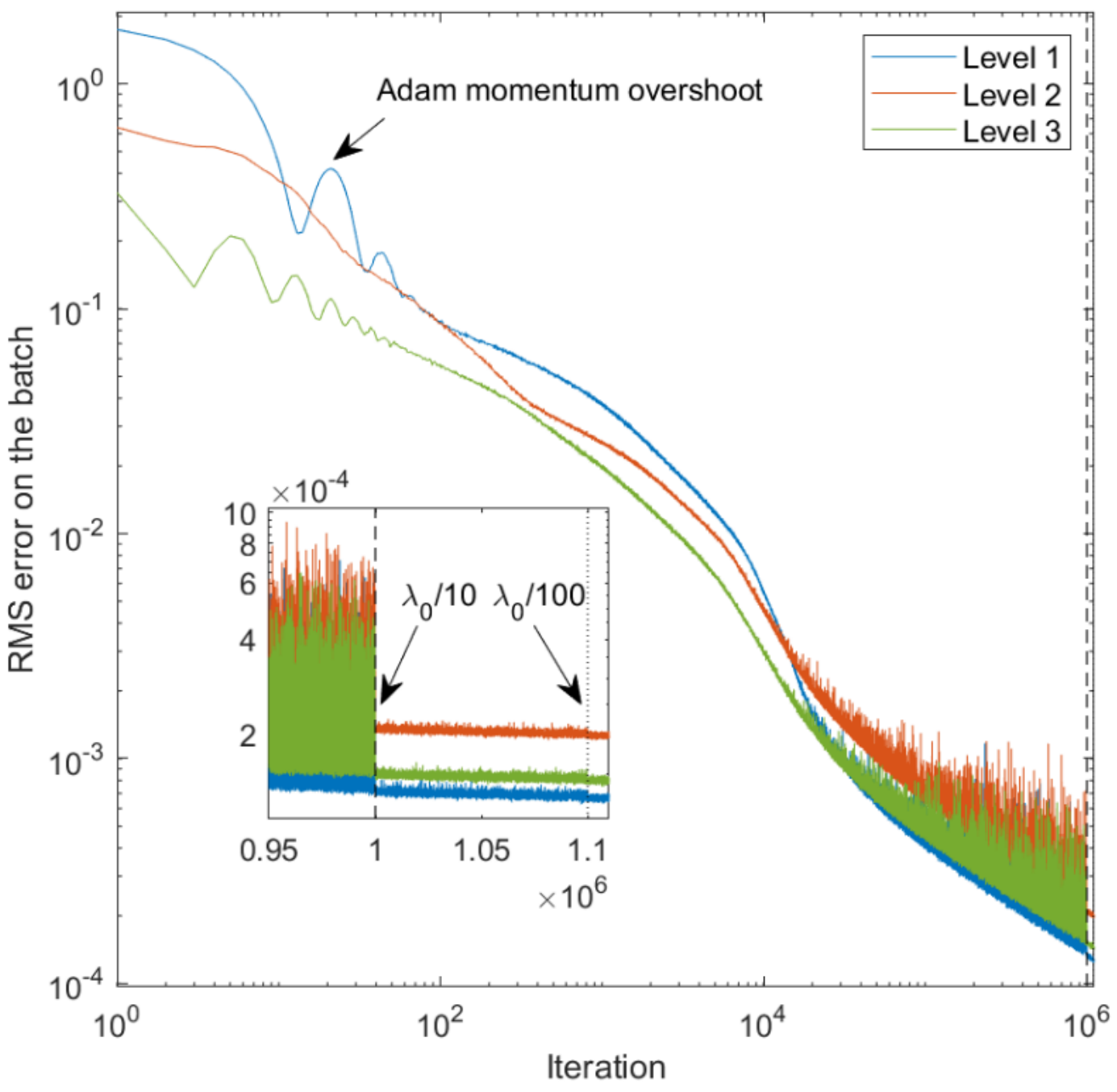

**Fig. 2.** Learning curves of the three networks: root mean square (RMS) error on the batch versus the number of iterations. The vertical lines mark the reductions of the learning rate to $\lambda_0/10$ (dashed) and $\lambda_0/100$ (dotted). The inset shows the iterations from $9.5 \times 10^5$ to the end, with a logarithmic vertical axis. The arrow marks the damped oscillations caused by the Adam momentum.

Relative to the spread of the energies (Table 1), the final error is $2.9 \times 10^{-3}$, $3.3 \times 10^{-3}$, and $2.4 \times 10^{-3}$ of the standard deviation for levels 1, 2, and 3. The second level is thus the hardest to learn and the third the easiest, although the third level has a spread similar to the second. The spread of the target values, which set the learning speed of the wave-function values in [26], is therefore not the only factor. This is not a consequence of the truncation of the third-level distribution at $e = 1$: the errors of the third level do not increase towards $e = 1$, and they are even slightly smaller there. To find the origin of this difference, we compared the three levels with a simple test that does not involve neural networks. We generated 4,000 additional potentials of types A and B and computed their energies by finite differences twice: once with the barrier $v = 1$ used throughout this work, and once with the barrier raised to 1.5, for which the third level is no longer truncated. Each potential was represented by its values in the well, averaged over groups of five neighbouring grid points (101 values). A principal component analysis of these profiles gives the directions along which the potentials differ most; the first 20 of them account for about 98% of the variance of the profiles, so each potential can be described by 20 numbers, its components along these directions. From these 20 numbers, each energy was predicted by a linear regression and by a quadratic regression, which also includes all the squares and products of the components. The regressions were fitted on 70% of the potentials and evaluated on the remaining 30%, with the same indicator as for the networks, the NRMSE. With the barrier at 1, the quadratic regression gives NRMSE of 0.116, 0.116, and 0.047 for $e^1$, $e^2$, and $e^3$. With the barrier at 1.5, the values are 0.096, 0.111, and 0.041 for the same potentials, and 0.098, 0.096, and 0.035 when the potentials without a third bound state at $v = 1$ are also included. The main feature found for the networks is thus reproduced, the third level being by far the easiest to predict, and it persists when the truncation is removed. The linear regression shows the reason most clearly: its NRMSE decreases from 0.455 for $e^1$ to 0.300 for $e^2$ and 0.165 for $e^3$. Higher states extend over the whole well and their probability densities become more uniform, so their energies approach a weighted average of the potential, which is a nearly linear function of it. The ground state, in contrast, is concentrated near the minimum of the potential and depends on the shape and position of this minimum in a strongly nonlinear way; the second level lies in between. For the quadratic regression the first two levels are about equally difficult, in agreement with the small difference between them found for the networks.

### 3.3. Validation and testing

The trained networks are applied to all 87,500 samples of the training set and of the validation set, and the accuracy indicators of Section 2.4 are compared. The probability densities of the error $\Delta e$ for the two sets are shown in Fig. 3, and the root mean square errors and NRMSE values are collected in Table 2.

For all three levels, the error distributions of the two sets are centred at zero, with mean errors of order $10^{-6}$, and nearly overlap. On the validation set, the root mean square error is only 12–14% larger than on the training set: $1.41 \times 10^{-4}$, $2.24 \times 10^{-4}$, and $1.64 \times 10^{-4}$, against $1.26 \times 10^{-4}$, $1.99 \times 10^{-4}$, and $1.44 \times 10^{-4}$. The corresponding NRMSE values, $3.2 \times 10^{-3}$, $3.7 \times 10^{-3}$, and $2.7 \times 10^{-3}$, give coefficients of determination above 0.99998. The training is therefore satisfactory, and the small gap between the training and validation errors shows no significant overfitting, even though each network has about $1.2 \times 10^5$ parameters for 87,500 training samples. The errors remain 20 to 45 times larger than the discretization errors of the reference energies (Section 2.1), so they come from the networks and not from the numerical solution of the problem. Since the reference energies are practically free of noise, the gap between training and validation reflects the interpolation error between training samples rather than the fitting of noise. Because the output is linear and unbounded, the estimate of a weakly bound third state may slightly exceed 1. This happens for 43 and 42 of the 87,500 training and validation samples, all with $e^3 > 0.999$ and $\tilde{e}^3 \leq 1.0004$, and for 40 and 69 samples of test sets C and D, with $e^3 > 0.996$ and $\tilde{e}^3 \leq 1.002$. Within about $2 \times 10^{-3}$ of the threshold $e = 1$, the networks therefore cannot decide whether the third state is bound; this is also the range in which the reference energies themselves depend on the position of the domain boundaries (Appendix A.4).

The networks are next applied to the two test sets, whose potentials, of types C and D, have shapes that never occurred in training. Figure 3 compares the error distributions on the test sets with those on the training and validation sets, and Table 2 gives the indicators.

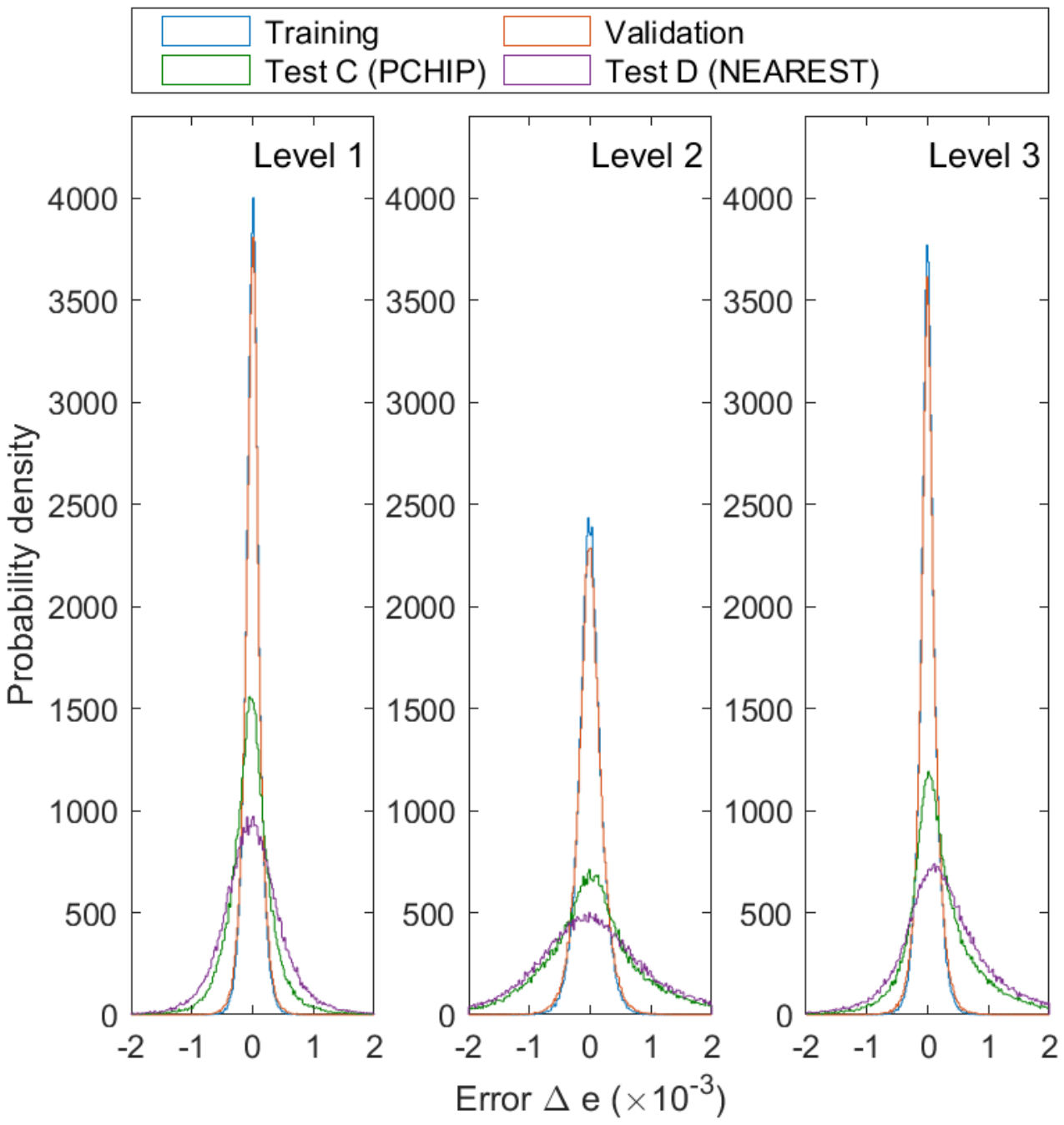

**Fig. 3.** Probability densities of the error $\Delta e$ of the estimated energies on the training, validation, and test sets, for levels 1, 2, and 3. Bins of width $2 \times 10^{-5}$, common to all panels. The horizontal axis is limited to $\pm 2 \times 10^{-3}$; up to 7% of the test errors of level 2 fall outside.

**Table 2.** RMS, mean error, and NRMSE of the estimated energies on the four data sets. Each displayed power of ten applies to all three values in its cell.

| Data set | Level | RMS | Mean error | NRMSE |
|---|---|---|---|---|
| Training | 1 / 2 / 3 | $1.26 / 1.99 / 1.44 \times 10^{-4}$ | $\approx 10^{-6}$ | $2.9 / 3.3 / 2.4 \times 10^{-3}$ |
| Validation | 1 / 2 / 3 | $1.41 / 2.24 / 1.64 \times 10^{-4}$ | $\approx 10^{-6}$ | $3.2 / 3.7 / 2.7 \times 10^{-3}$ |
| Test C | 1 / 2 / 3 | $4.28 / 9.01 / 6.31 \times 10^{-4}$ | $-0.4 / +0.8 / +2.0 \times 10^{-4}$ | $0.75 / 1.29 / 1.20 \times 10^{-2}$ |
| Test D | 1 / 2 / 3 | $5.61 / 10.9 / 8.19 \times 10^{-4}$ | $-0.1 / +1.1 / +2.7 \times 10^{-4}$ | $1.01 / 1.61 / 1.58 \times 10^{-2}$ |

On the test sets the root mean square errors grow by a factor of 3 to 5 with respect to the validation set, and the potentials of type D, which are piecewise constant, are harder than those of type C, which are smooth. The growth depends strongly on the level: NRMSE increases by a factor of 2.3 (C) and 3.1 (D) for the ground state, 3.5 and 4.4 for the second level, and 4.4 and 5.8 for the third. A systematic overestimation also appears and grows with the level, reaching $+2.0 \times 10^{-4}$ (C) and $+2.7 \times 10^{-4}$ (D) for the third level.

This ordering is the reverse of what the energy ranges alone would suggest. The ground-state energies of the test sets fall most often outside the training range (Section 3.1), yet the ground state is the best-predicted level. The loss of accuracy of the excited levels therefore comes mainly from the shape of the potentials rather than from extrapolation in energy. The most likely reason is spatial: the excited states extend over the whole well and, having shorter wavelengths, resolve details of the profile on smaller scales, while the ground state depends mainly on the region around the minimum of the potential. This complements the result of Section 3.2: within the family of training profiles, the energy of an excited state is close to an average of the potential and is easy to learn, but the remaining, nonlinear part registers changes of shape anywhere in the well. As already noted in [26], the networks learn not only the Schrödinger problem but also the patterns produced by the algorithms that generate the training potentials, and this second part of the learning weighs more for the excited states.

### 3.4. Analytically defined quantum wells

Finally, the networks are applied to 14 wells defined by simple analytic expressions, which belong to none of the data sets and are widely used in studies of quantum wells: square, parabolic, V-shaped, semiparabolic, and semitriangular wells, each in a deep and a shallow variant, and four further asymmetric wells in which the potential is flat or rises more slowly in the left half than in the right half (Table 3 and Fig. A1). The coefficients were chosen so that the wells satisfy the same constraints as the data sets: $v = 1$ outside the well, $0 \le v(\xi) \le 0.3 + 0.7\xi^2$ inside it, and three bound states. For each well, Table 3 gives the energies obtained by finite differences and the errors $\Delta e$ of the networks.

**Table 3.** Analytically defined wells: potential inside the well, energies $e$ of the three levels obtained by finite differences, and errors $\Delta e$ of the networks (Eq. (22)). Only the error columns are scaled by $10^{-4}$. For wells 11–14, the potential is given as $a \mid b$, with $v = a$ for $-1 \le \xi < 0$ and $v = b$ for $0 < \xi \le 1$. Outside the well, $v = 1$.

| No. | Well | $v(\xi)$, $\lvert\xi\rvert \le 1$ | $e^1$ | $\Delta e^1$ $(10^{-4})$ | $e^2$ | $\Delta e^2$ $(10^{-4})$ | $e^3$ | $\Delta e^3$ $(10^{-4})$ |
|---|---|---|---|---|---|---|---|---|
| 1 | Square, deep | 0 | 0.0817 | −105.15 | 0.3211 | −22.66 | 0.6926 | +0.87 |
| 2 | Square, shallow | 0.3 | 0.3760 | −3.59 | 0.5952 | −1.61 | 0.9124 | −0.35 |
| 3 | Parabolic | $0.8\xi^2$ | 0.2000 | +0.08 | 0.5970 | −1.62 | 0.9515 | −1.25 |
| 4 | Parabolic, shallow | $0.2 + 0.45\xi^2$ | 0.3526 | −5.87 | 0.6669 | −3.68 | 0.9707 | −1.33 |
| 5 | V-shaped | $0.6\lvert\xi\rvert$ | 0.2699 | −0.87 | 0.6447 | −2.19 | 0.9432 | −0.97 |
| 6 | V-shaped, shallow | $0.2 + 0.3\lvert\xi\rvert$ | 0.3788 | −5.00 | 0.6679 | −3.57 | 0.9537 | +0.09 |
| 7 | Semiparabolic | $0.2(\xi + 1)^2$ | 0.2334 | +9.70 | 0.5885 | −21.38 | 0.9299 | +6.48 |
| 8 | Semitriangular | $0.25(\xi + 1)$ | 0.2837 | +9.24 | 0.5669 | −10.44 | 0.8899 | +2.70 |
| 9 | Semiparabolic, shallow | $0.15 + 0.1(\xi + 1)^2$ | 0.3201 | +3.73 | 0.5954 | −6.92 | 0.9143 | +1.41 |
| 10 | Semitriangular, shallow | $0.15 + 0.12(\xi + 1)$ | 0.3357 | +1.00 | 0.5732 | −3.03 | 0.8953 | +1.19 |
| 11 | Step | $0 \mid 0.3$ | 0.1731 | +0.53 | 0.4985 | −2.87 | 0.8045 | +6.13 |
| 12 | Parabolic step | $0 \mid 0.3 + 0.7\xi^2$ | 0.1815 | +1.62 | 0.5961 | −21.40 | 0.9397 | +26.86 |
| 13 | Ramp | $0 \mid 0.7\xi$ | 0.1469 | −3.14 | 0.5043 | −5.69 | 0.8689 | +17.53 |
| 14 | Asymmetric parabolic | $0.4\xi^2 \mid 0.8\xi^2$ | 0.1705 | −4.23 | 0.5265 | −6.05 | 0.8945 | +5.17 |

For 12 of the 14 wells, the errors are below $2.2 \times 10^{-3}$ in absolute value on all three levels, within the spread of the errors on the test sets (Fig. 3). For the symmetric wells 2–6 they do not exceed $6 \times 10^{-4}$, which is of the same order as the largest errors on the training and validation sets. The largest errors appear for asymmetric wells in which one half is much deeper than the other: $\Delta e^2$ reaches $-2.1 \times 10^{-3}$ for the semiparabolic well and the parabolic step, and $\Delta e^3$ reaches $+1.8 \times 10^{-3}$ for the ramp and $+2.7 \times 10^{-3}$ for the parabolic step. These values are close to the 99th percentiles of $|\Delta e|$ on the test sets, $(2.9–3.5) \times 10^{-3}$ for the second level and $(2.1–2.6) \times 10^{-3}$ for the third. The asymmetry can be quantified by $|A| = |\langle v \rangle_+ - \langle v \rangle_-|$, the absolute difference between the mean potentials of the right and left halves of the well: the semiparabolic well ($|A| = 0.40$) and the ramp (0.35) lie at the 99th and 95th percentiles of the training set, and the parabolic step (0.535) lies beyond its largest value, 0.504. On the test sets, too, the root mean square errors of the excited levels grow with $|A|$, roughly doubling from the nearly symmetric to the most asymmetric potentials. The signs of the errors are systematic for these wells: $e^2$ is underestimated for all 14 wells, and $e^3$ is overestimated for all the asymmetric ones (7–14).

The deep square well (well 1) is a special case. Its first two energies, $e^1 = 0.0817$ and $e^2 = 0.3211$, lie below the lowest values in the training set, 0.1271 and 0.3538, so the networks must extrapolate, and the errors, $-1.05 \times 10^{-2}$ and $-2.3 \times 10^{-3}$, are the largest in Table 3. The potential $v = 0$ over the whole well has no counterpart among the random profiles, each of which reaches both 0 and the ceiling $0.3 + 0.7\xi^2$ somewhere in the well (Appendix). Its third energy, $e^3 = 0.6926$, is also below the training range (minimum 0.7243), yet its error is only $0.9 \times 10^{-4}$. Overall, the networks remain accurate for well shapes never seen in training, as long as the energies lie within the range covered by the training data.

## 4. Conclusions

We have shown that feed-forward networks with two hidden layers, trained on finite-difference solutions, predict the energies of the three lowest bound states of a particle in arbitrary one-dimensional confinement directly from the discretized potential, without any feature extraction. A separate network with the same architecture, the same data, and the same training conditions was used for each level, so the differences in accuracy between levels reflect the problem itself rather than design choices. On the training set the root mean square errors are $1.26 \times 10^{-4}$, $1.99 \times 10^{-4}$, and $1.44 \times 10^{-4}$ for levels 1, 2, and 3, i.e. $(2.4–3.3) \times 10^{-3}$ of the spread of the energies, and on the validation set they are only 12–14% larger, so the generalization gap is small.

Unlike most supervised studies, in which the test potentials are new realizations of the training ensemble, the networks were tested on two families of potentials produced by different algorithms, with profiles never seen in training, and on analytically defined wells. The training potentials themselves include abrupt steps and asymmetric profiles, typical of real heterostructures. On the test sets the errors grow 3–5 times, and the growth increases with the level: NRMSE increases by a factor of 2.3–3.1 for the ground state and 4.4–5.8 for the second excited state, which is also systematically overestimated. Since the ground-state energies of the test sets fall most often outside the training range, this loss of accuracy comes mainly from the shape of the potentials rather than from extrapolation in energy, most likely because the excited states extend over the whole well and are sensitive to details of the profile on smaller scales. On the analytic wells the errors stay within the spread of the test errors, except where the energies lie below the range covered by the training data, as for the deep square well.

Particular attention was paid to making the training both fast and accurate. All samples of a batch are processed simultaneously, so the forward pass and the back-propagation reduce to a few matrix products, computed in single precision. On a desktop computer with an Intel Core i7-4770 processor (four cores, no GPU), one iteration on a batch of 5,100 potentials takes about 42 ms. Once trained, the three networks give the energies of 1,000 potentials in about 12 ms, about 400 times faster than the finite-difference solution used for the reference energies. The parameters are updated with Adam, which gives each of them its own step size. The initial weights are scaled to the number of inputs of each layer and the output bias starts from the mean energy, so that training starts in a favourable regime, and the linear output avoids the saturation that would slow down the learning of weakly bound states near $e = 1$. The learning-rate schedule proved essential for accuracy: at a constant learning rate the parameters keep oscillating around the minimum and leave a random offset of the estimated energies, comparable to their error spread, whereas two short final stages with $\lambda_0/10$ and $\lambda_0/100$, about 10% of all iterations, remove this offset and lower the loss by about 30%. The discretization errors of the reference energies are 20–45 times smaller than the errors of the networks, so the accuracy reached is limited by the networks and not by the numerical solution of the problem.

This work continues our earlier studies of supervised learning for the Schrödinger equation in quantum wells. In [26], where networks with a single hidden layer, trained by gradient descent, predicted the ground-state energy and wave function in 1D wells, we proposed several directions for further work: deeper networks, training sets mixing potentials from several generation algorithms, adaptive learning parameters and momentum methods, the extension to 2D and 3D problems, and the prediction of excited energy levels. The extension to 2D was the subject of [27]. The present paper addresses the remaining directions, except the extension to 3D: the networks have two hidden layers, the training set combines two complementary generators while two other generators are used only for testing, the parameters are optimized with Adam, which combines momentum with adaptive steps for each parameter, and the excited levels are predicted and assessed with the same indicators as the ground state.

The immediate continuation is the prediction of the wave functions of the excited states and of the dipole matrix elements of the transitions between levels, $\langle\psi_i|\xi|\psi_j\rangle$. Together with the energies, these quantities determine the intersubband optical absorption and are needed in the design of heterostructures such as quantum cascade lasers [35, 36]. Since the sign of an eigenfunction is arbitrary, the networks should be trained on sign-independent quantities, such as the probability densities and the squared dipole matrix elements or the oscillator strengths. The level-dependent loss of accuracy found here also suggests that more diverse training sets, combining more generation algorithms, would mainly benefit the excited states.

## Acknowledgements

This work received no specific funding. The author declares no conflicts of interest.

## Data availability

The data and code will be made publicly available on Zenodo upon publication; until then, they are available from the author upon reasonable request. The material includes: (i) the training, validation, and test sets C and D, each with the 100,000 generated potentials sampled at the 1,501 grid points, the three lowest energies computed by finite differences, the type of each potential, and the indices of the 87,500 samples used in this work; (ii) the 14 analytically defined wells of Table 3 with their energies; (iii) the trained parameters of the three networks and their learning curves; (iv) MATLAB code that generates the four types of random potentials and the analytic wells, computes the reference energies, evaluates the trained networks according to Eqs. (3)–(5), and reproduces Figs. 1–3 and A1.

## Appendix. Generation of the data sets

### A.1. Common construction

All potentials are sampled on the grid $\xi_k = -3 + 0.004\,(k - 1)$, $k = 1, \ldots, 1{,}501$, and $v = 1$ outside the well. Inside the well ($|\xi| \leq 1$) each generator first builds a random profile $g(\xi)$ with values in $[0, 1]$, which is then multiplied by a ceiling function $c(\xi)$:

$$v(\xi) = c(\xi)\,g(\xi), \qquad c(\xi) = 0.3 + 0.7\,\xi^2, \qquad |\xi| \leq 1, \tag{A1}$$

so that $0 \leq v(\xi) \leq c(\xi)$ in the well. The ceiling rises from 0.3 at the centre of the well to 1 at its edges; the potential may therefore jump at $\xi = \pm 1$, but it never exceeds the barrier. Each generator produces 100,000 profiles from independent random numbers.

### A.2. Potentials of types A and B

For type A, the profile is built from a random Fourier series with $J = 10$ harmonics and period 2,

$$u(\xi) = \sum_{j=1}^{J} j^{-3/2} \left[ a_j \cos \pi j(\xi - \delta_c) + b_j \sin \pi j(\xi - \delta_s) \right], \tag{A2}$$

where $a_j$ and $b_j$ are independent standard normal variables and the shifts $\delta_c$ and $\delta_s$ are uniformly distributed in $[-1, 1]$. The factor $j^{-3/2}$ makes the higher harmonics progressively weaker, so the profiles are smooth. The series is first normalized to [0, 1] over the well, which gives the auxiliary function $t(\xi)$, and then passed through the smoothstep function $3t^2 - 2t^3$. The result is the profile $g(\xi)$ of Eq. (A1):

$$t(\xi) = \frac{u(\xi) - \min u}{\max u - \min u}, \qquad g(\xi) = 3t(\xi)^2 - 2t(\xi)^3. \tag{A3}$$

Since t takes values in [0, 1] and the smoothstep has zero slope at $t = 0$ and $t = 1$, the profile g also lies in [0, 1], with broader flat regions near the bottom and the top of the well. Finally, with probability 1/2 the profile is mirrored, $g(\xi) \rightarrow g(-\xi)$, so that potential asymmetries to the left and to the right are equally represented. Type B uses the same construction, with $J = 5$ and with the cosine and sine in Eq. (A2) replaced by the square waves $\mathrm{sgn}[\cos \pi j(\xi - \delta_c)]$ and $\mathrm{sgn}[\sin \pi j(\xi - \delta_s)]$. Its profiles are piecewise constant, with jumps inside the well.

### A.3. Potentials of types C and D

For types C and D, the profile is defined by random nodes. The number of interior nodes, m, is a random integer uniformly distributed between 4 and 14. Together with the ends of the well, the nodes are placed at

$$\xi_0 = -1, \qquad \xi_i = -1 + 2\,\frac{\sum_{l=1}^{i} d_l}{\sum_{l=1}^{m+1} d_l}, \quad i = 1, \ldots, m+1, \qquad d_l = 0.25 - \ln r_l, \tag{A4}$$

where $r_l$ are uniform random numbers in (0, 1); thus $\xi_{m+1} = 1$. The spacings are unequal, and the constant 0.25 in $d_l$ prevents nodes from being too close. The values at the nodes are

$$y_i = (r_i{}')^p, \qquad p = \exp(0.5\,z), \tag{A5}$$

where $r_i{}'$ are uniform random numbers in (0, 1) and z is a standard normal variable drawn once per profile; an exponent $p > 1$ favours low values and $p < 1$ high values. The values $y_i$ are normalized to [0, 1]. For type C, $g(\xi)$ is the PCHIP interpolant of the nodes, which introduces no overshoot, so g remains in [0, 1]. For type D, each grid point takes the value of the nearest node, which gives a piecewise-constant profile with jumps halfway between consecutive nodes.

### A.4. Reference energies and selection of the samples

For each potential, Eq. (2) is discretized with the three-point finite-difference formula on the 1,499 interior grid points, with $\psi = 0$ at the domain boundaries $\xi = \pm 3$, and the three lowest eigenvalues of the resulting sparse symmetric matrix are computed; their accuracy is discussed in Section 2.1. Only the potentials with three bound states, $e^3 < 1$, are kept. Out of the 100,000 potentials generated for each set, 87,859 (training), 87,930 (validation), 96,851 (test C), and 97,018 (test D) satisfy this condition, and the first 87,500 of each set are used. The selection thus rejects about 12% of the potentials of types A and B, but only about 3% of those of types C and D; its effect on the distribution of $e^3$ is discussed with Fig. 1 (Section 3.1). Weakly bound third states extend far into the barrier regions, so their energies depend on the position of the domain boundaries. To quantify this, the energies of 5,000 random samples of each set were recomputed on the extended domain $[-4, 4]$, with $v = 1$ in the added barrier regions and the same grid step. The first two levels change by less than $1.1 \times 10^{-7}$ and $2.6 \times 10^{-5}$, respectively. The third level decreases on average by $5 \times 10^{-5}$ for $e^3 < 0.8$, by $2 \times 10^{-4}$ for $0.8 \leq e^3 < 0.9$, by $8.5 \times 10^{-4}$ for $0.9 \leq e^3 < 0.95$, by $2.1 \times 10^{-3}$ for $0.95 \leq e^3 < 0.98$, and by $4.2 \times 10^{-3}$ (at most $6.0 \times 10^{-3}$) for $e^3 \geq 0.98$; the root mean square change over all samples is $(1.5–1.8) \times 10^{-3}$, almost the same for the four sets. Moreover, 30% of the training potentials discarded because $e^3 \geq 1$ have three bound states on $[-4, 4]$. The reference energies and the selection $e^3 < 1$ therefore refer to the problem as defined, with the domain boundaries at $\xi = \pm 3$; for the third level they do not represent the limit of infinitely wide barriers. This does not affect the comparison between the networks and the reference energies, which are computed for the same problem.

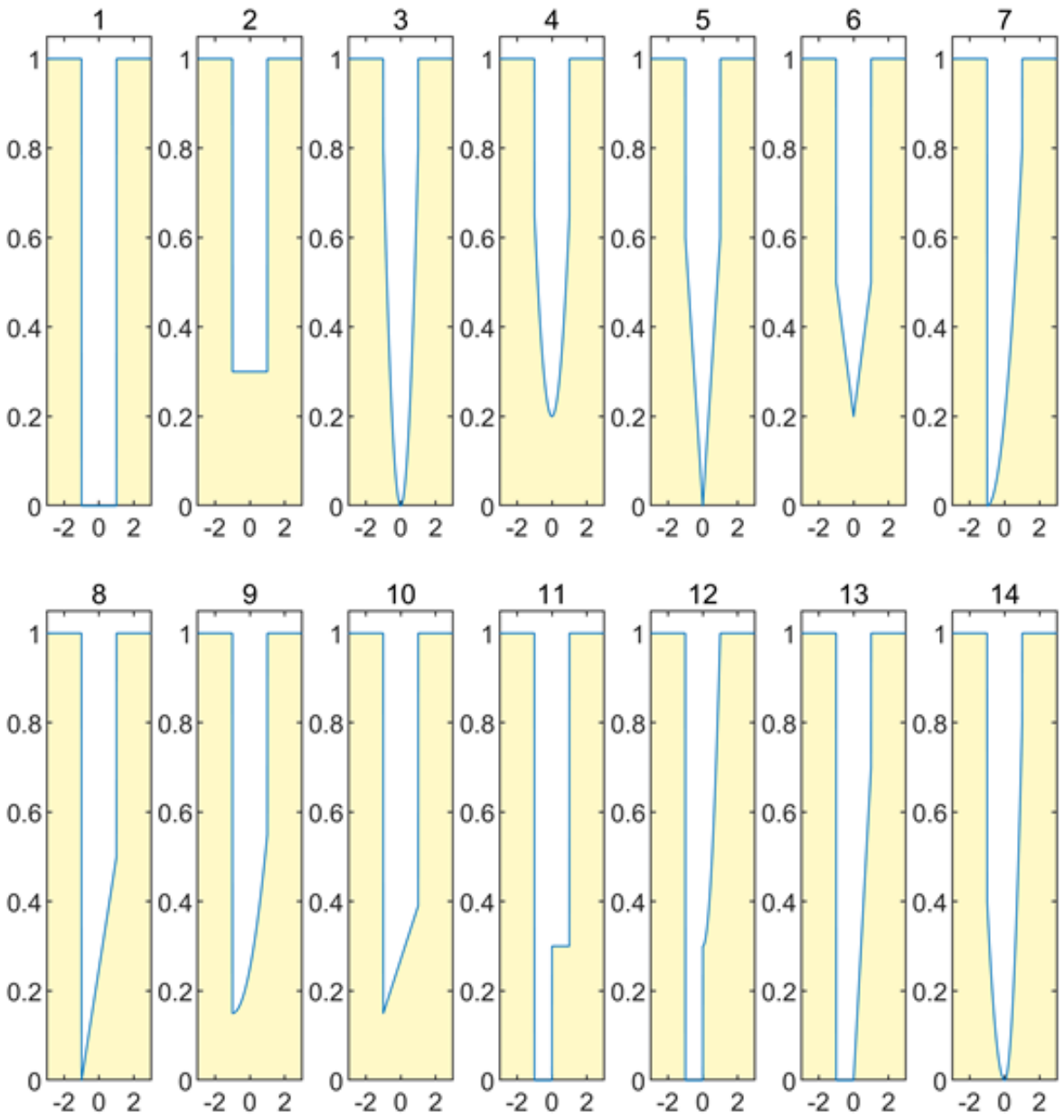

**Fig. A1.** The 14 analytically defined wells of Table 3 on the computational domain $[-3, 3]$; the panels are numbered as in the table. Inside the well, all profiles lie between 0 and the ceiling $0.3 + 0.7\xi^2$; in the barrier regions, $v = 1$.

## A.5. Analytically defined wells

The 14 wells used in Section 3.4 are defined by the expressions in Table 3 and shown in Fig. A1. Their coefficients were chosen so that every well satisfies the constraints of the data sets: $0 \leq v(\xi) \leq 0.3 + 0.7\xi^2$ inside the well, $v = 1$ in the barrier regions, and three bound states, with $e^3 \leq 0.971$. Their energies were computed with the same finite-difference scheme as the reference energies of the data sets.